\documentclass[11pt,a4paper]{article}
\usepackage[T1]{fontenc}
\usepackage[utf8]{inputenc}
\usepackage[hmargin=21.5mm,vmargin=20.5mm]{geometry}
\usepackage{amsmath,amssymb,amsthm,mathtools}
\usepackage{microtype,newtxtext,newtxmath}
\usepackage[hidelinks,bookmarks=false]{hyperref}
\newtheorem{theorem}{Theorem}
\newtheorem{lemma}[theorem]{Lemma}
\newtheorem{corollary}[theorem]{Corollary}

\def\FF{\mathcal F}
\def\kcs{{\sc $k$-CS}}

\newcommand{\bs}[1]{\mathbb{#1}}
\newcommand{\subs}{\subseteq}
\def\kca{{\sc $k$-CA}}
\hypersetup{pdfauthor={Amir Belgi and Zeev Nutov},
pdftitle={Constant-factor approximations for minimum-cost k-connected spanning subgraphs}}
\title{Constant-factor approximations for minimum-cost\\
$k$-connected spanning subgraphs}
\author{Amir Belgi\\\small Independent Researcher, Israel
\and Zeev Nutov\\\small The Open University of Israel, Ra'anana, Israel}
\date{}
\begin{document}
\setlength{\abovedisplayskip}{6pt plus 2pt minus 2pt}
\setlength{\belowdisplayskip}{6pt plus 2pt minus 2pt}
\maketitle
\begin{abstract}
In 1996 Khuller asked for a constant-factor approximation for finding
a minimum-cost $k$-node-connected spanning subgraph of an undirected
graph with arbitrary nonnegative edge costs. For graphs on $n$ nodes the previous general
guarantee was $O(1+\log\min\{k,n-k\})$. We give the first constant ratios for
all $n$ and $k$. Our polynomial-time
algorithms achieve $12-11/(n-k)$ for directed graphs and
$23-20/(n-k)$ for undirected graphs, relative to the standard biset LP.

Our main tool is rounding at a tight biset, called a pivot.
The inequalities of bisets comparable to the pivot define an integral
polytope. Meeting the pivot demand with equality then enforces the
demands of all bisets crossing it. A degree cover induces a metric
in which small inner parts of uncovered bisets have small diameter.
We group them into areas of bounded overlap and round locally.
Both algorithms follow from a covering theorem for positively crossing
supermodular biset functions satisfying an additional uncrossing condition.
\end{abstract}

\section{Introduction}\label{sec:intro}

A graph is \textbf{$k$-connected} if it has more than $k$ nodes and deleting
fewer than $k$ nodes always leaves it connected, or strongly connected
in the directed case. In 1996 Khuller~\cite{Khuller1996} asked for a
constant-factor approximation for finding a minimum-cost $k$-connected
spanning subgraph of an undirected graph with arbitrary edge costs.
Khuller and Raghavachari~\cite{KhullerRaghavachari1995} had asked a year
earlier for the stronger ratio of $2$. We answer Khuller's question for
all $n$ and $k$ and obtain a constant ratio for directed graphs as well.
\begin{center}
\fbox{\begin{minipage}{0.91\linewidth}
\centering\underline{{\sc $k$-Connected Subgraph} ({\kcs})}\par\smallskip
\raggedright
\emph{Input:} An integer $k\ge1$ and a simple $k$-connected graph $G=(V,E)$ with costs $c_e\ge0$.\\
\emph{Output:} A minimum-cost $J\subs E$ such that $(V,J)$ is $k$-connected.
\end{minipage}}
\end{center}

\subsection{Results}\label{sec:results}

Put $n=|V|$ and $d=n-k$. The previous general bound
$O(1+\log\min\{k,d\})$ from successive augmentations~\cite{BelgiNutovAugmentation}
is logarithmic in $n$ for $d=\lfloor\sqrt n\rfloor$.

\begin{theorem}\label{thm:main}
{\kcs} admits approximation ratio $12$ for directed graphs and $23$ for
undirected graphs.
\end{theorem}

All algorithms run in polynomial time. All ratios are relative to the
standard biset LP~\eqref{eq:lp} and thus also bound its integrality gap.
Appendix~\ref{sec:degree} sharpens the ratios to $12-11/d$ and
$23-20/d$, respectively, and gives better bounds for small $d$.

Increasing connectivity one unit at a time can accumulate a harmonic
sum even when each augmentation has a constant approximation ratio.
We fix the target $k$ and measure progress by the smallest inner
part of an uncovered positive biset, the side of a deficient cut with
no outgoing purchased edge. We cover small inner parts in areas of
bounded overlap by rounding at tight bisets. Once every remaining
inner part has size at least a constant fraction of $d$, the same
rounding procedure finishes in a single area.

\subsection{Previous work}

For unit costs, Cheriyan and Thurimella~\cite{CheriyanThurimella2000}
obtained ratio $1+1/k$ for both directed and undirected graphs.
For arbitrary costs, Cheriyan, Vempala, and Vetta~\cite{CVV2003}
obtained $O(\log k)$ for undirected graphs with $n\ge6k^2$.
Kortsarz and Nutov~\cite{KortsarzNutov2005} gave an
$O(\log k\cdot\min\{\sqrt{k},(n/d)\log k\})$ bound in both models. Their survey~\cite{KortsarzNutov2007}
listed improving the approximation ratio for {\kcs} among its open problems.
Fakcharoenphol and
Laekhanukit~\cite{FakcharoenpholLaekhanukit2012} obtained $O(\log^2 k)$
for all $n,k$, and Nutov~\cite{Nutov2014} obtained
$O(\log k\cdot\log(n/(n-k)))$, with logarithms in these bounds taken
to be at least one.

For undirected graphs, Cheriyan and V\'egh~\cite{CheriyanVegh2014} gave
the first constant ratio when $n$ is sufficiently large relative to $k$.
Their algorithm achieves ratio $6$ for $n\ge k^3(k-1)+k$ by preprocessing
the graph so that iterative rounding applies. Fukunaga, Nutov, and
Ravi~\cite{FukunagaNutovRavi2015} extended the ratio of $6$ to $n\ge k^3$.
Nutov~\cite{Nutov2022}
obtained ratio $4+2/\ell$ for every integer $\ell\ge1$ with $n\ge 2^{\ell-1}k^{2\ell+1}$. These give smaller constants
in their respective ranges.

One approach to {\kcs} is to increase connectivity by one at a time.
Ravi and Williamson~\cite{RaviWilliamson1995} used this approach for undirected
graphs in 1995. They later showed that their augmentation algorithm can cost
$\Omega(k)$ times the minimum cost of a single augmentation~\cite{RaviWilliamson2002}.
Nutov~\cite[Section~4]{Nutov2009OpenQuestion} asked whether this one-step problem,
{\sc $k$-Connectivity Augmentation} ({\kca}), admits a constant approximation for all $k$, and returned to the
question in~\cite{Nutov2014,NutovSurvey2018}. For undirected graphs it was
raised again by G\'alvez et al.~\cite{GalvezEtAl2023} and in
Hyatt-Denesik's thesis~\cite[Chapter~5]{HyattDenesik2024}.

Belgi and Nutov~\cite{BelgiNutovAugmentation} obtained ratios $13/4$
for directed and $17/3$ for undirected {\kca}, relative to the augmentation LP.
Starting with a minimum-cost degree cover leaves at most $\min\{k,d\}$
augmentations. Indeed, at connectivity $i<k$ each shore of an
uncovered cut of boundary size $i$ has at least $k-i+1$ nodes.
Dividing the target LP solution by $k-i$ gives a feasible augmentation
solution, so summing $1/(k-i)$ gives the bound in Section~\ref{sec:results}.

\paragraph*{Covering small cuts.}
Suppose a spanning subgraph is given for free. We must cover every
cut left without an edge after fewer than $k$ node deletions.
This is a node-connectivity analogue of {\sc Small Cuts Cover}
\cite{Simmons2026,NutovSmallCuts,NutovKoren2026}, where the cuts to be covered are
specified by their edge capacities. The node version is equivalent
to {\kcs}. Give the existing edges cost zero in one direction of the
reduction, and start with the empty subgraph in the other.
An added edge covers every cut it crosses for which both endpoints
survive.

\subsection{From connectivity to covering bisets}\label{sec:problem}

We work with directed graphs until Section~\ref{sec:undirected}.
A \textbf{biset} on $V$ is a pair $\bs A=(A,A^+)$ with $A\subs A^+\subs V$.
We call $A$ its \textbf{inner part}, $A^+$ its \textbf{outer part},
$\partial\bs A=A^+\setminus A$ its \textbf{boundary}, and
$A^*=V\setminus A^+$ its \textbf{co-set}. Its \textbf{shores} are
$A$ and $A^*$.
A biset is \textbf{proper} if both shores are nonempty. An edge
\textbf{covers} $\bs A$ if it goes from $A$ to $A^*$.
For any edge set $I$ put $\delta_I(\bs A)=\{uv\in I:u\in A,\ v\in A^*\}$.
A biset is \textbf{uncovered} by $I$ if $\delta_I(\bs A)=\varnothing$.
An edge set covers a family if it covers each of its bisets.
Biset inclusion, intersection and union are componentwise. Two bisets
are \textbf{comparable} if one contains the other. Their intersection
and union are their \textbf{corners}. They \textbf{cross} if they share
an inner node and a co-set node.

\paragraph*{Coverage and demand.}
For {\kcs} the \textbf{demand} of a proper biset is
$f(\bs A)=k-|\partial\bs A|$. A spanning subgraph is $k$-connected
if and only if it covers every proper biset of positive demand.
Indeed, deleting the boundary of an uncovered biset leaves no edge
from $A$ to $A^*$. Conversely, a directed cut with no outgoing edge
after deleting fewer than $k$ nodes gives such a biset.

One edge thus suffices to cover $\bs A$, yet the standard LP, in
the set-pair formulation of Frank and Jord\'an~\cite{FrankJordan1995},
requires $f(\bs A)$ units of coverage. We reconcile the two by giving
each edge capacity $k$ as soon as we buy it. For a set $J$ of purchased
edges the \textbf{residual demand} on a proper biset is
\[
            f_J(\bs A)=k-|\partial\bs A|-k|\delta_J(\bs A)|.
\]
Every biset covered by $J$ now has nonpositive demand. Every
uncovered biset keeps its original demand.

\medskip
\noindent
\textbf{Giving purchased edges capacity $k$ preserves the full LP.}
Let $x\in[0,1]^{E\setminus J}$ and write $x(\bs A)$ for the sum of
$x_e$ over edges covering $\bs A$. Suppose $x(\bs A)\ge f_J(\bs A)$
for every proper biset. We claim that even with unit capacities on $J$,
\[
           x(\bs A)+|\delta_J(\bs A)|\ge k-|\partial\bs A|
           \qquad\text{for every proper $\bs A$}.
\]
Otherwise choose a violating biset minimizing $|\delta_J(\bs A)|$.
Some edge of $J$ covers it. Since $|\partial\bs A|\le k-2$ and $n>k$,
one shore has at least two nodes. Move the endpoint of this edge on
that shore to the boundary. The biset remains proper, the left side
drops by at least one and the right side by exactly one, contradicting
minimality: the violation persists, while fewer edges of $J$ cover
the new biset. The converse is immediate.

Taking $x=0$ shows that every $k$-connected spanning subgraph satisfies
the unit-capacity inequalities. The equivalence uses the full family.
On a subfamily we use only the following implication. A fractional
solution remains feasible for every biset still uncovered, since no
purchased edge contributes to its inequality.
Appendix~\ref{sec:lp-comparison} shows that replacing all positive demands
by one can weaken the LP by an unbounded factor even for $k=n-\sqrt n$.

\subsection{Main ideas}

Giving purchased edges capacity $k$ can also be viewed as an iterative
relaxation of the Frank--Jord\'an LP. Whenever we buy an edge, we drop
the inequalities of all bisets it covers, so the restriction of the
original fractional solution to the remaining edges stays feasible
throughout the algorithm.
Three ideas turn this observation into a constant ratio.
\begin{itemize}
\item \textbf{Small inner parts first.}
We first cover all positive bisets with fewer than $d/10$ inner
nodes. Once every remaining inner part has size at least $d/10$,
one application of the area cover lemma suffices.
\item \textbf{Choosing areas from a degree cover.}
We first buy edges to give every node indegree and outdegree at
least $k$. The resulting out-neighborhoods determine which small inner parts
can remain uncovered. We group these inner parts in sets $U\subseteq V$
called \textbf{areas}. Area restrictions were used in~\cite{Nutov2022}.
Here the degree cover determines the areas through a metric on the
nodes. An edge can help cover a biset with $A\subseteq U$
only if its tail lies in $U$. This makes the number of areas containing
each node the key to the cost bound.
\item \textbf{Rounding at a tight biset.}
Iterative rounding usually buys an edge with a large fractional
value~\cite{Jain2001}. For {\kcs} there are extreme points with
arbitrarily small maximum coordinate~\cite{AazamiEtAl2013}.
Instead, a nonintegral extreme point in an area forces a positive biset
with small inner part whose inequality holds with equality.
We call it a \textbf{pivot}.
Keeping only inequalities of bisets comparable to the pivot gives an
integral polytope. Meeting the full demand of the pivot with equality
then guarantees the full demand of every positive biset crossing it. Within each area we choose the pivots small enough to ensure that they have
disjoint inner parts.
\end{itemize}

Our first bound for directed graphs is $23$. The proof separates
the cost of covering one area from the overlap among the areas.
Appendix~\ref{sec:seven}
improves the decomposition, giving ratio $13$. Appendix~\ref{sec:save}
saves the last unit in the rounding step.

\subsection{A general covering theorem}\label{sec:general}

Let $f$ be an integer-valued function on proper bisets, extended by zero
to nonproper bisets. Its \textbf{positive family} is
$\FF=\{\bs A:f(\bs A)>0\}$. Our goal is to cover $\FF$.
For the current edge set $E$ write $x(I)=\sum_{e\in I}x_e$,
$c(I)=\sum_{e\in I}c_e$ and $cx=\sum_{e\in E}c_ex_e$. We measure the cost of a cover against
\begin{equation}\label{eq:lp}
 P(f)=\{x\in[0,1]^E:x(\bs A)\ge f(\bs A)\quad(\bs A\in\FF)\},
 \qquad \tau(f)=\min\{cx:x\in P(f)\}.
\end{equation}
For general $f$, $\tau(f)$ need not be a lower bound on the cost
of covering $\FF$ once.

The \textbf{restriction} $f|_{\mathcal R}$ agrees with $f$ on
$\mathcal R\subseteq\FF$ and is zero elsewhere. After buying $I$ we
restrict $f$ to the \textbf{residual family} of bisets in $\FF$
uncovered by $I$. Every $x\in P(f)$ remains feasible on $E\setminus I$
for this restriction, since no edge of $I$ covers a remaining biset.

\paragraph*{Uncrossing.}
For $\bs A,\bs B\in\FF$ consider the inequality
\begin{equation}\label{eq:uncross}
 f(\bs A)+f(\bs B)\le f(\bs A\cap\bs B)+f(\bs A\cup\bs B).
\end{equation}
We use two conditions, both for all $\bs A,\bs B\in\FF$.
\begin{subequations}
\begin{align}
 A\cap B\ne\varnothing,\quad A^*\cap B^*\ne\varnothing
 &\quad\Longrightarrow\quad\eqref{eq:uncross}\text{ holds},
 \label{eq:cross}\\
 A\cap B\ne\varnothing,\quad |A\cup B|\le d
 &\quad\Longrightarrow\quad\eqref{eq:uncross}\text{ holds}.
 \label{eq:small}
\end{align}
\end{subequations}
Condition~\eqref{eq:cross} is \textbf{positive crossing supermodularity}.
If~\eqref{eq:uncross} holds whenever $A\cap B\ne\varnothing$, we say that
$f$ is \textbf{positively intersecting supermodular}.

Condition~\eqref{eq:small} extends to biset functions the regularity
property of biset families~\cite{Nutov2014}, which goes back to
Jord\'an's uncrossing lemma for tight sets~\cite[Lemma~1.2]{Jordan1995}.
For a $\{0,1\}$-valued function, \eqref{eq:small} is precisely
$(k-1)$-regularity of $\FF$ in the terminology of~\cite{Nutov2014}.
The bound $|V\setminus(A\cup B)|\ge (k-1)+1$
then requires both corners to belong to $\FF$ whenever $A$ and $B$
intersect.

\paragraph*{Restrictions used in the proof.}
Conditions~\eqref{eq:cross} and~\eqref{eq:small} survive each of the following restrictions.
We may require $A\subseteq U$ for a fixed $U$, require $A^*$ to avoid
a fixed set, or keep only bisets uncovered by $I$. Indeed, for two
retained bisets, every positive corner is retained. For the last
restriction this follows from \textbf{cut submodularity}. For each edge,
its covering indicators on the two bisets sum to at least their sum
on the two corners. In particular, for $x\ge0$,
\[
 x(\bs A)+x(\bs B)\ge x(\bs A\cap\bs B)+x(\bs A\cup\bs B).
\]

\begin{theorem}\label{thm:generic}
Let $(V,J)$ be a simple digraph with all indegrees and outdegrees at
least $k$, and put $d=|V|-k$. Let $E$ be a set of directed edges on
$V$ with nonnegative costs. Let $f$ be an integer-valued biset function,
zero on nonproper bisets, with positive family $\FF$. Suppose $f$
satisfies \eqref{eq:cross} and \eqref{eq:small}, $P(f)\ne\varnothing$,
and every $\bs A\in\FF$ satisfies
$|\partial\bs A|<k$ and $\delta_J(\bs A)=\varnothing$.
Then one can cover $\FF$ at cost at most $11\tau(f)$ in polynomial
time given the oracle of Section~\ref{sec:impl}.
\end{theorem}
The edges of $J$ need not belong to $E$.

\paragraph*{Applying Theorem~\ref{thm:generic} to {\kcs}.}
Return to $f(\bs A)=k-|\partial\bs A|$ on proper bisets and put
$\tau=\tau(f)$. Buy a minimum-cost \textbf{degree cover} $J$, i.e.,
an edge set with all indegrees and outdegrees at least $k$.
The singleton-shore inequalities with empty boundary give these bounds,
and their matrix is a bipartite incidence matrix. Thus $c(J)\le\tau$.

The positive family $\FF_J$ of $f_J$ consists precisely of the proper bisets
of boundary size less than $k$ uncovered by $J$. To verify
\eqref{eq:cross} and \eqref{eq:small}, observe that the formula
$k-|\partial\bs A|-k|\delta_J(\bs A)|$ is supermodular on all bisets
by modularity of the boundary size and cut submodularity.
In~\eqref{eq:cross} both corners are proper. In~\eqref{eq:small}
the intersection is proper, and a nonproper union has boundary size
$n-|A\cup B|\ge k$. Replacing its nonpositive value by zero preserves
the inequality.

An optimum of $P(f)$ restricted to $E\setminus J$ is feasible for
$P(f_J)$. Applying Theorem~\ref{thm:generic} to $f_J$ on these edges
therefore gives a $k$-connected spanning subgraph of cost at most
\[
                    c(J)+11\tau(f_J)\le12\tau .
\]
This proves the directed part of Theorem~\ref{thm:main} given
Theorem~\ref{thm:generic}. For undirected graphs, simply bidirecting the graph
would give $24$. Section~\ref{sec:undirected}
saves one by choosing the degree cover directly in the undirected graph.

\section{The directed algorithm and its analysis}\label{sec:plan}

We view the areas as a hypergraph on $V$. The \textbf{weighted degree}
of a node is the sum of the weights of the areas containing it, counting
repetitions.

The directed degree cover costs at most $\tau$. We next cover all positive
bisets with $|A|<t$ using areas of weighted degree at most $L$.
This costs at most $L\tau$. We then cover the remaining bisets
in the single area $V$ at cost at most $C\tau$. The ratio is
$1+L+C$.
\begin{center}
\begin{tabular}{lcccc}
\hline
 & Threshold $t$ & Weighted degree $L$ & Completion $C$ & Ratio\\ \hline
Metric balls (main text) & $d/10$ & 16 & 6 & 23\\
Sharper decomposition (Appendix~\ref{sec:seven}) & $d/8$ & 7 & 5 & 13\\
Sharper rounding (Appendix~\ref{sec:save}) & $d/8$ & 7 & 4 & 12\\ \hline
\end{tabular}
\end{center}
For Theorem~\ref{thm:generic} the degree cover is given. The same
argument gives $(L+C)\tau(f)$, first $22\tau(f)$ and finally $11\tau(f)$.

\paragraph*{Covering an area.}
For an area $U\subseteq V$ write
\[
 \FF[U]=\{\bs A\in\FF:A\subseteq U\},\qquad \tau(U)=\tau(f|_{\FF[U]}).
\]
The cost of covering $\FF[U]$ depends on how much $|U|$ exceeds $d$
and on a lower bound $p$ on the inner sizes of bisets in $\FF[U]$.
The digraph $J$ plays
no role in the next lemma. We apply the lemma only with $d=n-k$.

\begin{lemma}[Area cover]\label{lem:local}
Let $d\ge1$ be an integer, $p\ge2$, and $U\subseteq V$. Let $f$ be an integer-valued
biset function, zero on nonproper bisets, with positive family $\FF$
and $P(f|_{\FF[U]})\ne\varnothing$. Suppose its restriction to $\FF[U]$
satisfies \eqref{eq:cross} and \eqref{eq:small}, every $\bs A\in\FF[U]$ has $|A|\ge p$, and
\begin{equation}\label{eq:one}
 \left|\bigcup\{A:\bs A\in\FF[U],\ v\in A^*\}\right|<d
 \qquad(v\in V).
\end{equation}
Put $\alpha=\lceil\max\{0,|U|-d\}/p\rceil$ and $\beta=\lceil d/(2p)\rceil$.
One can cover the bisets of $\FF[U]$ with $|A|\le d/2$ at cost at most
$(\alpha+1)\tau(U)$. One can cover all of $\FF[U]$ at cost at most
$(\beta+1)\tau(U)$.
\end{lemma}
\noindent
We use the first bound when $|U|\le d+5p$, and the second for $V$
once $p\ge d/10$. Each then gives a factor of at most six.

\paragraph*{Deficient sets and their representation.}
In $(V,J)$ let $N[u]$ be the \textbf{closed out-neighborhood}
of $u$, consisting of $u$ and its out-neighbors. Put
$N[A]=\bigcup_{u\in A}N[u]$.
Call a nonempty set $A$ \textbf{deficient} if
\[
                       |N[A]|<k+|A|.
\]
Under the assumptions of Theorem~\ref{thm:generic}, every $\bs A\in\FF$
has a deficient inner part, since $N[A]\subseteq A^+$.
In fact, $(A,N[A])$ is the smallest biset with inner part $A$
uncovered by $J$. For $|A|\le d$, it is proper whenever $A$ is
deficient. Thus $J$ alone tells us which small sets to consider.

Fix a threshold $0<t\le d/2$. Call a set \textbf{small} if its size is
less than $t$. Each area $U$ has a cutoff $s$ and a weight measuring
the cost of covering the bisets assigned to it.
\begin{itemize}
\item An \textbf{integral area} has $\min\{|U|,2s\}\le d$ and contains
no deficient subset of size in $(s,2s]$. It \textbf{represents} all
deficient subsets of $U$ of size at most $s$ and has weight one.
For $|U|\le d$ take $s=|U|$.
\item A \textbf{pivot area} has $|U|>d$ and $s>0$. Every deficient
subset of $U$ of size at most $s$ must already be represented by an
integral area. The pivot area represents all small deficient subsets
of $U$ and has weight $1+\lceil (|U|-d)/s\rceil$.
\end{itemize}

\paragraph*{The role of the degree cover.}
With $J=\varnothing$ every nonempty set is deficient. For $t>2$
a decomposition of the above form must represent every pair, forcing weighted degree
at least $(n-1)/(d-1)$ at \emph{each} node. Indeed, an integral
area representing a pair has size at most $d$, since otherwise its
required gap is impossible. A pivot area with $s\ge2$ adds no new
pairs, and one with $s<2$ and weight $w$ has
$|U|-1\le d-1+2(w-1)\le w(d-1)$. Each unit of weight at a
node accounts for at most $d-1$ partners. For fixed $d>20$ this lower
bound tends to infinity with $n$.

The degree cover changes which sets are deficient. Nodes in a small
deficient set must now have nearly the same closed out-neighborhoods.
If $u,v\in A$, then $|N[u]\cup N[v]|\le |N[A]|<k+|A|$,
while each neighborhood has size at least $k+1$. We use this
observation to construct areas of bounded weighted degree.

\begin{lemma}[Decomposition]\label{lem:decomp}
Let $(V,J)$ be a simple digraph with all indegrees and outdegrees at
least $k$, and put $d=|V|-k$. For either
$(t,L)=(d/10,16)$ or $(d/8,7)$ one can construct in polynomial time
integral and pivot areas $U_1,\ldots,U_m$ with weights $w_i$ as above,
representing every deficient set of size less than $t$, such that
\begin{equation}\label{eq:degree}
                  \sum_{i:v\in U_i}w_i\le L\qquad(v\in V).
\end{equation}
\end{lemma}

\noindent
Summing~\eqref{eq:degree} over all nodes gives
$m\le\sum_{i=1}^m w_i|U_i|\le Ln$ (assuming w.l.o.g.\ that all areas are nonempty).

\paragraph*{Charging the areas.}
Every edge covering a biset in $\FF[U_i]$ has its tail in $U_i$. Thus for a single
optimal $x\in P(f)$,
\begin{equation}\label{eq:charge}
 \sum_i w_i\tau(U_i)
 \le\sum_{uv\in E}c_{uv}x_{uv}\sum_{i:u\in U_i}w_i
 \le L\tau(f).
\end{equation}
We now show that $w_i\tau(U_i)$ suffices to cover all bisets
whose inner parts are represented by $U_i$.

\begin{proof}[Proof of Theorem~\ref{thm:generic} and of
Theorem~\ref{thm:main} for digraphs, given Lemmas~\ref{lem:local} and~\ref{lem:decomp}]
No singleton is deficient by the outdegree bound. For each $v$,
all inner parts in~\eqref{eq:one} avoid $v$ and its in-neighbors in $J$,
so their union has size at most $n-k-1$. Both bounds persist as we buy edges.

Compute both collections of Lemma~\ref{lem:decomp} from $J$ alone.
Process the integral areas first and the pivot areas second, in any
order within each collection. In each area $U$ the LP for the uncovered bisets in $\FF[U]$
still has value at most $\tau(U)$, by restriction.

\emph{Integral areas.} Keep the uncovered bisets in $\FF[U]$ with
$|A|\le s$. If two inner parts intersect, their union has size at
most $\min\{|U|,2s\}\le d$. A positive union biset has deficient
inner part, so the gap $(s,2s]$ forces its size to be at most $s$.
The intersection also meets the cutoff. Thus \eqref{eq:small} gives positive
intersecting supermodularity on this restriction. Its LP is integral
by Lemma~\ref{lem:criterion} below, giving a cover of cost at most $\tau(U)$.

\emph{Pivot areas.} For a pivot area $U$ with cutoff $s$, all
uncovered bisets in $\FF[U]$ now have inner size at least
$p=\max\{2,s\}$. Apply the first bound of Lemma~\ref{lem:local} to
this residual family. Since $t\le d/2$, this covers every remaining
small inner part in $U$ within the stated weight times $\tau(U)$.

\emph{Completion.} We have covered every biset in $\FF$ with
$|A|<t$ at cost at most $L\tau(f)$ by~\eqref{eq:charge}. Use the
second bound of Lemma~\ref{lem:local} on the residual family with
$U=V$ and $p=\max\{2,t\}$. For $t=d/10$ we have $\beta\le5$, giving
$L+C=16+6=22$. For $t=d/8$ we have $\beta\le4$, giving $7+5=12$.
Appendix~\ref{sec:save} saves one when $\beta=4$, so in all cases
with $t=d/8$ we obtain $7+4=11$. Adding the degree cover gives the
three ratios in the table.
\end{proof}

\section{Area covers by tight pivots [Lemma~\ref{lem:local}]}\label{sec:area}

Let $d,p,\alpha,\beta$ be as in Lemma~\ref{lem:local}. We use
$f,\FF$ locally for the function and its positive family after restriction.
For $x\in P(f)$, a biset $\bs S\in\FF$ is \textbf{$x$-tight} if
$x(\bs S)=f(\bs S)$. We call a tight biset chosen for rounding a
\textbf{pivot}. A single pivot lets us cover many bisets while charging
only part of $x$. We bound the cost in two ways, by counting pivots and by
counting charges to each edge.

\subsection{When is an extreme point integral?}

In a family of tight bisets, two incomparable members may contain a
common minimal member or be contained in a common maximal member. Fractionality forces
both kinds of branching at the \emph{same} biset. We need only
pairs for which uncrossing fails.

\begin{lemma}[Five-biset obstruction]\label{lem:criterion}
Let $f$ be integer-valued, zero on nonproper bisets, and satisfy
\eqref{eq:cross}. If $x$ is a nonintegral extreme point of $P(f)$,
there are five $x$-tight bisets $\bs X,\bs B,\bs Y,\bs P,\bs Q\in\FF$ with
\[
 \bs X\subsetneq\bs B\subsetneq\bs Y,\qquad
 \bs X\subsetneq\bs P,\qquad \bs Q\subsetneq\bs Y
\]
such that \eqref{eq:uncross} fails for both $\bs B,\bs P$ and
$\bs B,\bs Q$. In particular, $B^*\cap P^*=\varnothing$ and
$B\cap Q=\varnothing$.
\end{lemma}

Indeed, $B$ and $P$ share $X$, while $B^*$ and $Q^*$ share $Y^*$.
The two disjointness assertions follow from~\eqref{eq:cross}.
We prove the lemma in Section~\ref{sec:integrality}.

\paragraph*{Integral areas.}
For a positively intersecting supermodular function, $\bs B$ and
$\bs P$ satisfy~\eqref{eq:uncross} since both contain $\bs X$.
Hence $P(f)$ is integral. This intersecting special case is also a
standard integrality theorem of Frank~\cite{Frank2009}.
In particular, under~\eqref{eq:small},
we can cover $\FF[U]$ at cost at most $\tau(U)$ whenever $|U|\le d$.

\begin{lemma}[Tight inner parts]\label{cor:large}
Let $f$ be integer-valued, zero on nonproper bisets, and satisfy
\eqref{eq:cross} and \eqref{eq:small}. Suppose $p\le |A|<d$ for every
$\bs A\in\FF$. At every nonintegral extreme point $x$ of $P(f)$
there are $x$-tight bisets $\bs S,\bs T$ with
\[
                   |S|<d/2,\qquad |T|>d/2+p .
\]
\end{lemma}
\begin{proof}
Take the five bisets of Lemma~\ref{lem:criterion}. The disjoint sets
$B,Q$ lie in $Y$, so the smaller has size at most $|Y|/2<d/2$.
Also $B\cap P$ contains $X$, yet $\bs B,\bs P$ violate~\eqref{eq:uncross}.
Hence $|B\cup P|>d$ by \eqref{eq:small}, giving
\[
 |Y|+|P|\ge |B|+|Q|+|P|
 \ge |B\cup P|+|X|+|Q|>d+2p .
\]
The larger of $Y,P$ has size greater than $d/2+p$.
\end{proof}

\paragraph*{Pivot covers.}
Fix $x\in P(f)$ and an $x$-tight $\bs S\in\FF$.
We want to cover every biset crossing $\bs S$. We also need to cover
each $\bs A\in\FF$ with $A\cap S\ne\varnothing$ and $|A\cup S|\le d$,
even if the co-sets are disjoint. In both cases~\eqref{eq:uncross}
holds for $\bs A$ and $\bs S$.

A \textbf{pivot cover} of $\bs S$ is an edge set $K$ satisfying
$|\delta_K(\bs S)|=f(\bs S)$ and
$|\delta_K(\bs A)|\ge f(\bs A)$ for every $\bs A\in\FF$ satisfying
\eqref{eq:uncross} with $\bs S$.
It suffices to impose the inequalities of bisets comparable to $\bs S$.
This lets us charge only edges that cover one of these bisets.

Let $E_{\bs S}$ consist of the edges covering some $\bs B\in\FF$
comparable to $\bs S$. Such an edge has its tail in $S$ if
$\bs B\subseteq\bs S$, or its head in $S^*$ if $\bs S\subseteq\bs B$.
In the latter case the tail may lie outside $S$. This is why disjoint
pivot inner parts alone do not bound the number of charges to an edge.

\begin{lemma}[Pivot cover]\label{lem:pivot}
Let $f$ be integer-valued, zero on nonproper bisets, and satisfy
\eqref{eq:cross}. Given $x\in P(f)$ and an $x$-tight $\bs S\in\FF$, one can compute
a pivot cover of $\bs S$ of cost at most $\sum_{e\in E_{\bs S}}c_ex_e$.
\end{lemma}

\begin{proof}
Keep only the constraints of bisets comparable to $\bs S$.
The corners of two crossing bisets in this subfamily are still
comparable to $\bs S$, so positive crossing supermodularity is preserved.
To apply Lemma~\ref{lem:criterion}, suppose its five bisets exist.
If $\bs B\subseteq\bs S$, then $\bs P\subseteq\bs S$ by incomparability
with $\bs B$, so $B^*\cap P^*$ contains $S^*$. If $\bs S\subseteq\bs B$,
then $\bs S\subseteq\bs Q$ for the same reason, so $B\cap Q$ contains $S$.
Both cases are impossible. The restricted polytope is integral.

Restricting $x$ to $E_{\bs S}$ gives a feasible point on the face
$z(\bs S)=f(\bs S)$. Take a minimum-cost integral point $z$ on
this face, extending it by zero on the other edges.

If $\bs A,\bs S$ satisfy~\eqref{eq:uncross}, each corner is
comparable to $\bs S$ and its inequality holds for $z$ (trivially
if its demand is nonpositive).
Hence
\[
 z(\bs A)+z(\bs S)\ge z(\bs A\cap\bs S)+z(\bs A\cup\bs S)
 \ge f(\bs A\cap\bs S)+f(\bs A\cup\bs S)\ge f(\bs A)+f(\bs S).
\]
Since $z(\bs S)=f(\bs S)$, we obtain $z(\bs A)\ge f(\bs A)$.
\end{proof}

\subsection{Two ways to use the same pivot}

We return to Lemma~\ref{lem:local}. Every $\bs A\in\FF[U]$ has
$|A|<d$ by~\eqref{eq:one}, since $A^*$ is nonempty. The restrictions
in Section~\ref{sec:general} preserve \eqref{eq:cross} and
\eqref{eq:small}. Thus Lemma~\ref{cor:large} applies throughout.

Start with $\mathcal R=\FF[U]$. Whenever we buy edges, delete the
bisets they cover from $\mathcal R$. We may also \textbf{set aside}
bisets, removing them from $\mathcal R$ until the end. In the loop use only unpurchased edges covering some $\bs A\in\mathcal R$.
\begin{enumerate}
\item Find a minimum-price extreme point $x$ of $P(f|_{\mathcal R})$.
If $x$ is integral, buy its support and stop.
\item Otherwise choose an $x$-tight $\bs S$ with $|S|<d/2$.
Buy its pivot cover at the original costs. Set aside bisets and
update prices as specified below. Repeat.
\end{enumerate}
Only the second bound requires restoration. To finish the whole area, restore all unpurchased edges at their
original costs and all bisets of the original $\FF[U]$ still uncovered.
This is simply a residual family, so both uncrossing conditions hold.
Every restored biset was set aside. The first rule sets aside bisets
too large to be $\bs S$ in Lemma~\ref{cor:large}, the second bisets
too small to be $\bs T$. Either way, the final LP is integral.

\paragraph*{What survives a pivot cover?}
If $\bs A\in\mathcal R$ survives the purchase and $A\cap S\ne\varnothing$,
then
\begin{equation}\label{eq:survive}
                 A^*\cap S^*=\varnothing,\qquad |A\cup S|>d .
\end{equation}
Otherwise \eqref{eq:cross} or \eqref{eq:small} guarantees coverage.
In particular $|A|>d/2$. Each later pivot avoids $S$ in its
inner part. The pivot inner parts are pairwise disjoint.

\paragraph*{First rule. Count pivots.}
Use the original costs throughout. After each pivot cover set aside
all remaining bisets whose inner parts meet $S$. Equivalently, delete
$S$ from the current area. Each deletion removes at least $p$ nodes,
and once the area has size at most $d$ its LP is integral.
There are at most $\alpha$ pivot covers and one integral purchase.
Each costs at most $\tau(U)$ by restriction and Lemma~\ref{lem:pivot}.

This covers every biset with $|A|\le d/2$ for $(\alpha+1)\tau(U)$.
We stop here when only these bisets are required. Those still
uncovered have $|A|>d/2$ by~\eqref{eq:survive}.

\subsection{Second rule. Count charges to each edge}\label{sec:round}

Keep the area fixed. For a node $v$, let $h(v)$ count the pivots
chosen so far with $v\in S^*$. Put
\[
                         q=\beta-1=\lceil d/(2p)\rceil-1 .
\]
If $q=0$, then $p\ge d/2$ and Lemma~\ref{cor:large} gives integrality.
Otherwise, after each pivot cover increase $h(v)$ by one for $v\in S^*$.
Set aside every remaining $\bs A\in\mathcal R$ with $h(v)=q$ for
some $v\in A^*$. The counter then stays at $q$, since no later
pivot has $v$ in its co-set.

\paragraph*{The counter threshold.}
Fix $\bs A\in\mathcal R$ and $v\in A^*$. Each of the $h(v)$ pivots
counted at $v$ has inner part disjoint from $A$, since otherwise
$\bs A$ would have crossed that pivot. These pairwise disjoint inner parts
have size at least $p$. Together with $A$ they lie in the union
in~\eqref{eq:one} for the original family. Hence
\begin{equation}\label{eq:visits}
                        |A|+h(v)p<d .
\end{equation}
At the moment we set $\bs A$ aside, $|A|<d-qp\le d/2+p$.
This time the final LP is integral because no inner part is large
enough to be $T$ in Lemma~\ref{cor:large}.

\paragraph*{Prices.}
Give each edge $\beta$ \textbf{credits}. Its \textbf{price} is its
cost times its remaining number of credits. At a pivot $\bs S$ charge
one credit to each edge in $E_{\bs S}$ for the family just before
the purchase.

For an edge $uv$ still in use, call a charge with $v\notin S^*$
an \textbf{extra charge}. It requires $u\in S$, so there is at most
one by disjointness. At the start of an iteration,
\begin{equation}\label{eq:credits}
 \#\text{ charges to }uv\ \le\ h(v)+
 \begin{cases}1&\text{if there was an extra charge},\\0&\text{otherwise}.\end{cases}
\end{equation}
Since $uv$ covers a biset in $\mathcal R$, we have $h(v)\le q-1$.
At most $q=\beta-1$ credits have been spent.

\paragraph*{Paying for a purchase.}
Let $\pi$ be the current prices, $\Phi$ the minimum of $\pi x$
over $P(f|_{\mathcal R})$, and $x$ an optimum. Denote the new minimum by $\Phi'$ and the new prices by
$\pi'$, setting $\pi'_e=0$ on edges removed from use. Restricting
$x$ to the remaining edges preserves feasibility, so
\begin{equation}\label{eq:drop}
 \Phi-\Phi'\ \ge\ \pi x-\pi'x
       =\sum_e(\pi_e-\pi'_e)x_e .
\end{equation}
At a pivot, every edge of $E_{\bs S}$ loses a credit or disappears.
The sum is at least $\sum_{e\in E_{\bs S}}c_ex_e$, which pays
for the pivot cover by Lemma~\ref{lem:pivot}. At an integral optimum
each purchased edge has $x_e=1$ and price at least $c_e$.

The local extreme optimum may change after every purchase, since
\eqref{eq:drop} compares successive minima using the old optimum.
The drops telescope from $\beta\tau(U)$. Restricting the initial
area optimum pays at most $\tau(U)$ for restoration.
This gives $(\beta+1)\tau(U)$ and proves Lemma~\ref{lem:local}.\qed

\section{A decomposition by balls [Lemma~\ref{lem:decomp}]}\label{sec:decomp}

We prove Lemma~\ref{lem:decomp} for $t=d/10$. We may assume $t>2$,
since the outdegree bound excludes deficient singletons. We measure
the similarity of closed out-neighborhoods by a metric.

This is related to the sparse covers of Awerbuch and Peleg~\cite{AwerbuchPeleg1990}. They enclose
each set of a given graph cover in a cluster, trading cluster radius
against the number of clusters through a node. Here the cost of an
area depends on its cardinality and cutoff. Two properties of our
metric let us bound the weighted degree by a constant.

\subsection{The metric}

Define
\[
 \rho(u,v)=|N[u]\cup N[v]|-k\quad(u\ne v),\qquad \rho(u,u)=0 .
\]
This is a metric. For the triangle inequality, the two unions through
$v$ count $N[v]$ twice, and $|N[v]|\ge k+1$. We use only the following two bounds, where $z_+=\max\{z,0\}$.
\begin{align}
 \operatorname{diam}(A)&<|A| &&\text{for every deficient set }A,
 \label{eq:diam}\\
 \sum_{u\in V}(d-\rho(u,v))_+&<d^2 &&(v\in V).
 \label{eq:common}
\end{align}
The first follows from $|N[A]|<k+|A|$. For $u\ne v$,
$d-\rho(u,v)$ counts nodes outside both neighborhoods. At most
$d-1$ nodes lie outside $N[v]$, each outside at most $d-1$
neighborhoods by the indegree bound. Including $u=v$ gives at most
$d+(d-1)^2<d^2$.

The rest of the proof works in any finite metric satisfying
\eqref{eq:common}, for any family of sets of size at least two
satisfying~\eqref{eq:diam}. The diameter bound tells us how far to
enlarge a ball. The sum bound controls the overlap of the enlarged balls.

Write $B_r(v)$ and $\overline B_r(v)$ for the \textbf{open} and
\textbf{closed balls} of radius $r$ about $v$. All balls are taken
in the current set of nodes with the original distances.

\paragraph*{Plan.}
If every closed ball of radius $3t$ has at most $d$ nodes, we can
use integral areas alone. Otherwise we choose a smallest radius
$r$ at which a closed ball has more than $d$ nodes. Inside a slightly
larger ball we can use the very same procedure at scale $r/3$,
then a pivot area. The choice of $r$ is what makes the smaller
scale work.

\subsection{Using integral areas at one scale}

\begin{lemma}\label{lem:pack}
Let $0<p\le d/2$. Suppose every open ball of radius $3p$ in $U$
has at most $d$ nodes. All deficient subsets of $U$ of size at most
$p$ can be represented by at most $1+\lceil (|U|-d)_+/p\rceil$
integral areas contained in $U$.
\end{lemma}

\begin{proof}
Work on a copy of $U$. While more than $d$ nodes remain, choose an
integer $p<a\le2p$ and a node $v$ with $|B_a(v)|\ge a$, if possible.
Take $B_{a+p}(v)$ as an integral area and delete $B_a(v)$ from the copy.
The enlarged ball has at most $d$ nodes. By~\eqref{eq:diam}, it contains
every deficient set of size at most $p$ in the copy meeting $B_a(v)$.

Take the remainder as one integral area. If it has more than $d$ nodes,
use cutoff $p$. A deficient set of size $a\in(p,2p]$ would lie
in the open ball of radius $a$ about any of its nodes, contradicting
the stopping rule. Each deletion removes more than $p$ nodes, giving
the stated bound.
\end{proof}

\subsection{Choosing the areas}

Start with $W=V$. While a closed ball of radius at most $3t$
in $W$ has more than $d$ nodes, choose such a ball
$\overline B_r(z)$ of minimum radius. Put
\[
 D=\overline B_{r+t}(z),\qquad
 Y=\overline B_{r+2t}(z)\setminus\overline B_r(z),
 \qquad p=r/3 .
\]
We will delete $D$ from $W$. The area $Y$ takes care of small sets
that meet $D$ and extend outside it.
\begin{itemize}
\item Take $Y$ as an integral area.
\item Inside $D$ apply Lemma~\ref{lem:pack} at scale $p$. Take $D$
itself as a pivot area with cutoff $p$.
\end{itemize}
Delete $D$ from $W$, leaving $Y\setminus D$ in $W$.
When the loop ends, apply Lemma~\ref{lem:pack} to $W$ at scale $t$.

\paragraph*{Sizes and weights.}
For $r\le j<d$ write $|\overline B_j(z)|=d+e$. In~\eqref{eq:common}
at $z$, count $d$ nodes at distance at most $r$ and the other $e$
nodes at distance at most $j$. This gives
\[
 d(d-r)+e(d-j)<d^2,\qquad e<\frac{dr}{d-j}.
\]
Taking $j=r+2t\le5t$ gives $|Y|<2r\le6t<d$.
Taking $j=r+t\le4t$ gives
\[
                      |D|-d<5r/3=5p .
\]
By minimality of $r$, every \emph{open} ball of radius $3p=r$
in $D$ has at most $d$ nodes. Any larger one would fit in
a closed ball of strictly smaller radius. At most six integral areas suffice inside $D$,
and $D$ itself has weight at most six.

\paragraph*{Feasibility.}
Consider a small deficient set $A$ at the first deletion it meets.
Since $\operatorname{diam}(A)<t$, we have $A\subseteq\overline B_{r+2t}(z)$.
If $A$ meets $\overline B_r(z)$ then $A\subseteq D$, and otherwise
$A\subseteq Y$. The final application of Lemma~\ref{lem:pack}
handles sets meeting no deletion, by the stopping rule.

\paragraph*{Weighted degree.}
Fix a node $v$. The sum in~\eqref{eq:common} is less than $100t^2$.
Each time $v$ belongs to $Y$, the ball $\overline B_r(z)$
supplies $d$ nodes at distance at most $2r+2t\le8t$ from $v$.
They contribute at least $20t^2$ to the sum. Different deletions
supply disjoint groups of nodes.

If $v$ is deleted with $D$, use the current ball only once, counting
it for $D$. It contributes at least $30t^2$, since $2r+t\le7t$. Thus $v$ belongs to at most three earlier
sets $Y$. Counting also the current $Y$, the integral areas inside
$D$ and the pivot area $D$, its weighted degree is at most
\[
                             3+1+6+6=16 .
\]
If $v$ survives to the final application of Lemma~\ref{lem:pack},
each enlarged ball containing $v$ supplies at least $a$ deleted nodes
at distance at most $2a+t$. Their contribution is at least
\[
                 a(9t-2a)\ge7t^2\qquad(t<a\le2t).
\]
Every area through $v$ except possibly the last contributes
at least $7t^2$ on a disjoint group of nodes. The degree of $v$ is at most
$1+\lfloor100/7\rfloor=15$. This proves the first part of
Lemma~\ref{lem:decomp}.\qed

\section{The five-biset obstruction [Lemma~\ref{lem:criterion}]}\label{sec:integrality}

Suppose $x$ is nonintegral. We first choose a basis of tight bisets
in which every incomparable pair violates~\eqref{eq:uncross}.
If the five bisets do not exist, we can split the basis into two
classes, one ordered as a forest and one as a reversed forest.
Taking differences in opposite directions in the two classes will
give a totally unimodular matrix.

\paragraph*{Uncrossing.}
Let $F=\{e:0<x_e<1\}$ for the extreme point $x$ in
Lemma~\ref{lem:criterion}. By extremality the characteristic vectors
$a_{\bs A}$ of $\delta_F(\bs A)$ for tight bisets span $\mathbb R^F$, as in iterative rounding~\cite{Jain2001}.
We uncross these rows using a strictly concave potential.
If two tight bisets satisfy~\eqref{eq:uncross}, then
\[
 x(\bs A)+x(\bs B)\ge x(\bs A\cap\bs B)+x(\bs A\cup\bs B)
 \ge f(\bs A\cap\bs B)+f(\bs A\cup\bs B)\ge x(\bs A)+x(\bs B).
\]
Every positive corner is tight and every other corner has
zero vector. Cut submodularity holds edge by edge, so equality gives
$a_{\bs A}+a_{\bs B}=a_{\bs A\cap\bs B}+a_{\bs A\cup\bs B}$.

Choose a vector in the cone of the tight vectors outside every
proper subspace spanned by a subset of them. This is possible since
the cone is full-dimensional and there are finitely many such subspaces.
Among its nonnegative representations by nonzero tight vectors minimize
\[
 \sum_{\bs A}\lambda_{\bs A}\,h_{\bs A}(2n-h_{\bs A}),
 \qquad h_{\bs A}=|A|+|A^+|.
\]
Each coefficient $\lambda_{\bs A}$ is bounded by any coordinate
of the chosen vector where $a_{\bs A}$ has a $1$. If incomparable bisets in the support
satisfy~\eqref{eq:uncross}, transfer the smaller coefficient from
both to their corners, omitting zero vectors. The two values of $h$
keep their sum and move farther apart, contradicting minimality by
strict concavity.

The support spans $\mathbb R^F$, since otherwise its span would
be one of the excluded subspaces. Choose a basis from it and
order the corresponding bisets $\mathcal T$ by inclusion.
Incomparable members violate~\eqref{eq:uncross}, so they do not cross.
The members covered by an edge form a chain. They form an
\textbf{interval} in $\mathcal T$, since the edge covers every
member between two it covers.

\paragraph*{The two classes.}
Suppose the configuration of Lemma~\ref{lem:criterion} is absent.
Put $\bs B\in\mathcal T$ in $\mathcal U$ if $\bs B$ and some
incomparable $\bs P\in\mathcal T$ contain a common minimal member
$\bs X$ of $\mathcal T$.
Put $\mathcal L=\mathcal T\setminus\mathcal U$.
Every member containing such a $\bs B$ still has co-set disjoint
from $P^*$, so it remains incomparable to $\bs P$ and contains $\bs X$.
Thus $\mathcal U$ is upward closed.

Two incomparable members containing a common minimal member of
$\mathcal T$ both belong to $\mathcal U$ by definition. Two incomparable
members $\bs B,\bs Q$ contained in a common maximal member $\bs Y$
of $\mathcal T$ both belong to $\mathcal L$. Indeed, if $\bs B\in\mathcal U$, its
witnesses $\bs X,\bs P$ together with $\bs B,\bs Q,\bs Y$ give the
forbidden configuration.

In $\mathcal L$ the members above any one form a chain, and
in $\mathcal U$ the members below any one form a chain.
Incomparable members from different classes neither contain a common
minimal member nor are contained in a common maximal member of $\mathcal T$.

\paragraph*{Taking row differences.}
Use this basis as the rows of a square matrix on $F$.
Fixing the other coordinates leaves integer right-hand sides.
Consider a class in which the members below any one form a chain.
From each row subtract the original rows of its \textbf{immediate
successors}, the minimal strict supersets in the class. This triangular
operation preserves nonsingularity and integer right-hand sides.

In a column covering an interval in the class, all internal entries
cancel. Only a $+1$ at the largest covered member and a $-1$ at the
immediate predecessor of the smallest (if it exists) remain.
When the members above any one form a chain, reverse the order.

\paragraph*{Columns meeting both classes.}
Take row differences in $\mathcal U$ and reversed row differences
in $\mathcal L$, and negate the latter rows. A column \textbf{meets} a class if its edge covers a member.
A column meeting both classes covers a maximal member of $\mathcal L$
and a minimal member of $\mathcal U$. If it covers $\bs A\in\mathcal L$ and
$\bs B\in\mathcal U$, then $\bs A\subsetneq\bs B$. Every member of
$\mathcal L$ above $\bs A$ is comparable to $\bs B$, since both contain
a minimal member of $\mathcal T$ contained in $\bs A$. Hence it lies
below $\bs B$. Likewise every member of
$\mathcal U$ below $\bs B$ lies above $\bs A$.

Hence a column meeting both classes has just a $-1$ in $\mathcal L$
and a $+1$ in $\mathcal U$. Every column therefore has at most one
entry of each sign. The matrix is a submatrix of a directed
node--edge incidence matrix and is totally unimodular~\cite[\S19.3]{Schrijver1986}. Its unique solution is
integral, contradicting the definition of $F$.\qed

\paragraph*{Remark.}
For the uncrossed family $\mathcal T$ in the proof, absence of the
five-biset configuration is equivalent to the existence of a partition
$\mathcal T=\mathcal L\mathbin{\dot\cup}\mathcal U$, with $\mathcal U$
upward closed, such that two incomparable members belong to
$\mathcal U$ if they contain a common minimal member of $\mathcal T$
and to $\mathcal L$ if they are contained in a common maximal member
of $\mathcal T$.
The proof above constructs this partition. Conversely, the five-biset
configuration would force its central biset $\bs B$ to belong to
both classes.

For total unimodularity of directed incidence matrices, network
matrices and covering matrices of laminar biset families, see
Frank~\cite[Theorems~4.2.3, 4.2.5 and~4.2.9]{Frank2011}.

\section{Polynomial implementation}\label{sec:impl}

\paragraph*{Oracle for Theorem~\ref{thm:generic}.}
Given purchased edges $I\subseteq E$, nonnegative weights $y$ on
$E\setminus I$, and prescribed inclusions and exclusions of nodes in
each shore, maximize $f(\bs A)-y(\bs A)$ over $\bs A\in\FF$ uncovered
by $I$ satisfying the prescriptions.
Return the maximum and an inclusion-minimal maximizer if the
maximum is positive, or if it is zero and some $uv$ with $y_{uv}>0$
is prescribed to have $u\in A$, $v\in A^*$. In all other cases,
including an empty domain, report that neither case applies.
Here $y(\bs A)$ sums the weights of the edges covering $\bs A$.
The value and the maximizing biset determine $f(\bs A)$.
Positive maxima detect violations. The zero case locates tight bisets.

\paragraph*{Balls and cutoffs.}
Compute the distance table once. For $|W|>d$ the minimum radius in
Section~\ref{sec:decomp} is the minimum, over centers, of the
distance to the $(d+1)$st nearest node of $W$, counting the center. In Lemma~\ref{lem:pack} it suffices to try every center
and integer $a$ in the indicated range.

Only the remainder in Lemma~\ref{lem:pack} can require separation
with a cutoff $p$ in an area of size greater than $d$. If $p<2$ there
is nothing to cover. Otherwise take $a=\lfloor p\rfloor+1\le2p$.
Every open ball of radius $a$ in the remainder has at most $p$ nodes
by the stopping rule. Every required inner part lies in such a ball
by~\eqref{eq:diam}. Hence we can separate on each ball without a cutoff.

\paragraph*{Separation.}
A positive oracle maximum gives a violated inequality. Exclude inner
nodes outside the current area. In Section~\ref{sec:round} exclude
co-set nodes $v$ with $h(v)=q$. Check box constraints directly.
To restrict to
$\bs A\subseteq\bs S$, require $A\subseteq S$ and $S^*\subseteq A^*$.
Reverse both inclusions for $\bs A\supseteq\bs S$. Check the
equality $x(\bs S)=f(\bs S)$ of the pivot face directly.
At $y=0$, forcing $u\in A$ and $v\in A^*$ in these two tests decides
whether $uv\in E_{\bs S}$. 

\paragraph*{Finding a pivot.} To find a smallest tight inner part, try each edge $uv$ with
$x_{uv}>0$, forcing $u\in A$, $v\in A^*$ and taking $y=x$.
A maximum of zero identifies the tight bisets covered by $uv$.
They are closed under intersection by~\eqref{eq:uncross} and cut
submodularity, since both corners have $x$-value at least $x_{uv}>0$.
The oracle thus returns the least such biset. Every tight biset
is covered by some edge of positive value.

\paragraph*{Implementation for {\kcs}.}
Use a tail and a head copy of $V$.
Edges from the source to tails and from heads to the sink have
capacity one. Give diagonal pairs and purchased edges infinite
capacity and other pairs capacity $y_{uv}$ (zero for absent edges).
With source-side tails $A$ and sink-side heads $A^*$, a finite cut
has value $n+k+y(\bs A)-f(\bs A)$ for $f(\bs A)=k-|\partial\bs A|$. Pin copies to the prescribed
sides and try all distinct $u,v$ with $u\in A$, $v\in A^*$ to enforce
properness. For each pair take the smallest source side of a minimum
cut, obtained by residual reachability. Among the optimal candidates
choose an inclusion-minimal one. After the degree cover, include its edges
among the purchased edges in every test. Then $f_J=f$ on the
resulting domain. With $y=0$ require a strictly positive maximum.
For pivot searches a forced positive edge ensures that equality at
zero implies positive demand. For separation only positive maxima
matter. These tests implement all required oracle calls.

Optimization by separation~\cite[Chapter~6]{GLS1988}
followed by coordinate minimization on
optimal faces gives the required extreme points. The determinant
bound gives polynomial encoding length. The searches use polynomially
many parameters, each removal deletes at least one node from the
current set, and each rounding step buys a new edge. The appendices use the same oracle and only polynomially many
additional operations.

\section{Undirected graphs}\label{sec:undirected}

For an undirected edge, covering $\bs A$ means having one endpoint in
each shore. The same proof as in Section~\ref{sec:problem} gives the
LP~\eqref{eq:lp} and the equivalence for purchased edges. To separate
the undirected LP, put the value of each edge on both orientations.
Exactly one orientation contributes to each biset the edge covers.

We choose the degree cover in the undirected graph and then
bidirect the remaining graph. The following lemma pays
for the odd-set inequalities of the degree cover.

\begin{lemma}[Degree cover]\label{lem:odd}
Let $b$ be a nonnegative integer demand on the nodes of a simple
undirected graph. If $0\le z_e<1/2$ and $z(\delta(v))\ge b(v)$
for every $v$, then $y_e=z_e+2z_e^2$ belongs to the simple
$b$-edge-cover polytope.
\end{lemma}
\begin{proof}
The vector $y$ is in the unit box and satisfies the degrees. By the description of this
polytope~\cite[Chapter~34]{Schrijver2003}, it remains
to check
\begin{equation}\label{eq:bcover}
 y(E[U])+y(\delta(U)\setminus D)
 \ge\lceil (b(U)-|D|)/2\rceil
 \qquad (U\subs V,\ D\subs\delta(U)).
\end{equation}
Here $b(U)=\sum_{v\in U}b(v)$ and $E[U]$ denotes the edges induced by $U$
in the given graph. It suffices to test sets $U$ of positive-demand nodes. Removing
a zero-demand node and restricting $D$ to the new cut can only decrease
the left side and increase the right side. An internal edge exposed by
the removal still counts once.

Sum the degree inequalities for $z$ over $U$. At $z$, twice the slack
over the unrounded right side of~\eqref{eq:bcover} is at least
$z(\delta(U))+|D|-2z(D)\ge z(\delta(U))$. If this is at least one, the
rounded inequality holds. Otherwise assume $z(\delta(U))<1$ and
$U\ne\emptyset$. With $m=|U|$, we have
$2z(E[U])\ge b(U)-z(\delta(U))>m-1$, so $m\ge2$. By simplicity and
Cauchy--Schwarz, the increase on internal edges alone is
\[
 2\sum_{e\in E[U]} z_e^2
 \ge \frac{2z(E[U])^2}{\binom m2}>\frac{m-1}{m}\ge\frac12 .
\]
This covers the rounding in~\eqref{eq:bcover}.
\end{proof}

\begin{corollary}\label{cor:undir}
Suppose any directed degree cover can be completed at cost at most
$R$ times the residual LP value, where $R\ge1$. The undirected ratio
is at most $1+2R$.
\end{corollary}
\begin{proof}
Let $x$ be an optimal undirected LP solution of cost $\tau$.
We first find a degree cover $J$ with
\begin{equation}\label{eq:undcost}
            c(J)\le\tau+2Q,\qquad Q=\sum_{e\in J}c_ex_e .
\end{equation}
Buy all edges $H=\{e:x_e\ge1/2\}$. On the remaining graph find a
minimum-cost simple $b$-edge cover at prices $c'_e=c_e(1-2x_e)$,
where $b(v)=\max\{0,k-\deg_H(v)\}$~\cite[Chapter~34]{Schrijver2003}.
The restriction $z$ of $x$ to this graph meets the residual degrees.
By Lemma~\ref{lem:odd} the remaining cover costs at most
$\sum_{e\notin H}c'_e(z_e+2z_e^2)\le\tau$ at these prices, since
$(1-2z_e)(z_e+2z_e^2)\le z_e$. As $c'(H)\le0$, we have
$c'(J)\le\tau$, which is~\eqref{eq:undcost}.

Bidirect $J$ and give it to the directed algorithm as the degree cover.
Copying $x$ to both orientations of each remaining edge gives a feasible
residual solution of cost $2(\tau-Q)$. Keeping the underlying edges
of a directed completion gives total cost at most
\[
       c(J)+2R(\tau-Q)\le(1+2R)\tau-2(R-1)Q\le(1+2R)\tau .\qedhere
\]
\end{proof}

The ball decomposition and Lemma~\ref{lem:local} give $R=16+6=22$
and hence ratio $45$. Appendices~\ref{sec:seven} and~\ref{sec:save}
give $R=7+4=11$ and hence ratio $23$, proving the undirected part of
Theorem~\ref{thm:main}.

\paragraph*{An open question.}
The undirected LP gap can approach two already for $k=1$. On the unit-cost complete graph
the vector $x_e=1/(n-1)$ is feasible for the undirected LP, and the
singleton constraints certify its cost $n/2$. An optimal spanning
tree costs $n-1$. Can one exploit symmetry to cover the small shores
directly in the undirected graph and improve the ratio of $23$?

\paragraph*{AI disclosure.}
We used large language models to develop proof strategies, test arguments,
search for counterexamples, and revise the exposition. The authors are
responsible for checking the mathematical arguments and take full
responsibility for the results and their presentation.

\begingroup
\small
\bibliography{CS}
\endgroup

\appendix

\section{From 23 to 13 by a sharper decomposition}\label{sec:seven}

We prove the second part of Lemma~\ref{lem:decomp}. Put $d=8t$ and
assume $t>2$, since otherwise there are no small deficient sets.
A deficient set of size $a$ has diameter less than $a$. Enclosing it
in a ball of radius $a$ may double this bound. Instead we grow
neighborhoods around sets of diameter at most $81a/80$ that we can
list in polynomial time.

\subsection*{A.1\quad The sets we need}

For each integer $2\le a\le4t$ we use a list $\mathcal X_a$ of
subsets of $V$. In a working set $W$ each listed set $X_0$ gives
$X=X_0\cap W$. Call $X$ a \textbf{candidate of index $a$} if
$|X|\ge a$. The index, which may be smaller than $|X|$, determines
all size tests below. A candidate need not be deficient.

Write $N_r^W(X)=\{u\in W:\min_{v\in X}\rho(u,v)\le r\}$, omitting
$W$ when clear. The graph neighborhoods $N[u]$ and the metric are
fixed throughout. For $W'\subseteq W$, the same list entry gives
\begin{equation}\label{eq:lift}
 X'=X\cap W',\qquad N_r^{W'}(X')\subseteq N_r^W(X).
\end{equation}
In particular, any candidate in $W'$ comes from a candidate in $W$
of the same index.

Call a candidate \textbf{oversized} if $|N_t(X)|>d$.
For such a candidate we will delete $D$ from $W$ and use $Y$ for
small deficient sets meeting both $D$ and $W\setminus D$. Put
\begin{equation}\label{eq:pair}
\begin{array}{c|cc}
 & D & Y\\ \hline
 a\le1.5t & N_{2t}(X)&N_{3t}(X)\setminus N_t(X)\\
 a>1.5t & N_t(X)&N_{2t}(X)\setminus X .
\end{array}
\end{equation}
When the index is small we enlarge $D$ by one more step so that we
can subtract more than $d$ nodes in forming $Y$.

\begin{lemma}[Candidate lists]\label{lem:lists}
Let $(V,J)$ be a simple digraph with indegrees and outdegrees at least
$k$, let $d=|V|-k=8t$, and use the metric of Section~\ref{sec:decomp}.
In polynomial time one can construct lists $\mathcal X_a$ of size
$O(n^{24})$ each with the following properties.
\begin{enumerate}
\item Every deficient set of size at most $a$ is contained in a
listed set of $\mathcal X_a$.
\item In every $W\subseteq V$, each candidate $X$ of index $a$ has
$\operatorname{diam}(X)\le81a/80$.
\item For every oversized candidate, $|Y|\le d$ and
$0<|D|-d<1.5t$.
\item If $a\le4r$, $r\le3t/4$ and $|N_r(X)|>d$, then
$|N_{2t}(X)|<d+2r$.
\end{enumerate}
The last two assertions also hold in every working set $W$.
\end{lemma}

\subsection*{A.2\quad The decomposition}

First assume Lemma~\ref{lem:lists}. A deficient set of size $a$ in the current
set lies in a candidate of index $a$. Consequently, the absence of
candidates with indices in $(s,2s]$ certifies the gap required for
an integral area with cutoff $s$.

\paragraph*{Splitting $D$ once.}
We will need to represent all deficient subsets of $D$ of size at
most $r$. Choose $r\le s$ with $s\ge |D|-d$ and $2s\le4t$.
Suppose that in $D$ we have
\begin{equation}\label{eq:packtest}
 |N_r^D(Z)|\le d\quad\text{for each candidate $Z$ of index }s<a\le2s .
\end{equation}
If there is no such candidate, take $D$ itself as an integral area
with cutoff $s$. Otherwise choose any such $Z$ and take the two
integral areas
\[
                         N_r^D(Z),\qquad D\setminus Z .
\]
The first has size at most $d$ by~\eqref{eq:packtest}; the second
has size less than $d$ since $|Z|\ge a>s\ge |D|-d$.
A required set meeting $Z$ lies in the first area by~\eqref{eq:diam}.
Every other required set lies in the second.

\paragraph*{Algorithm.}
Start with $W=V$. In each iteration of phases 1 and 2 form $D,Y$
by~\eqref{eq:pair}, take $Y$ as an integral area, process a copy
of $D$ as follows, and delete $D$ from $W$.
\begin{enumerate}
\item While there is an oversized candidate of index $a\le3t$,
choose one minimizing $|D|$ among these candidates. Split $D$ as
above with $s=|D|-d$ and $r=s/2$. Also take $D$ as a pivot area
with cutoff $r$.
\item While any oversized candidate remains, choose one arbitrarily.
Split $D$ with $s=1.5t$ and $r=t$.
\item While $|W|>d$ and there is a candidate $X$ in $W$ of index
$2t<a\le4t$, take $N_t(X)$ as an integral area and delete $X$ from
$W$. Take the remainder as an integral area, with cutoff $2t$ if
its size exceeds $d$.
\end{enumerate}

\paragraph*{Why the splits work.}
In phase 1, $s<1.5t$ by part 3. If~\eqref{eq:packtest} fails,
the same list entry gives by~\eqref{eq:lift} a candidate $X$ in $W$
of index $a\le2s=4r<3t$ with $|N_r^W(X)|>d$. Since $r<t$, it
was eligible in phase 1. By part 4 its deletion set has size at most
\[
                     |N_{2t}^W(X)|<d+2r=d+s=|D|,
\]
contrary to our choice. In phase 2, $s\ge |D|-d$ by part 3, and
\eqref{eq:packtest} follows from the stopping rule of phase 1
and~\eqref{eq:lift}. The same inclusion ensures that an oversized
candidate cannot reappear as $W$ shrinks.

\paragraph*{Feasibility.}
At its first deletion, a small deficient set meeting $D$ lies in
$D$ or in $Y$ by~\eqref{eq:pair} and its diameter bound. In phase 1
the split represents all deficient subsets of $D$ of size at most
$r$, justifying the pivot area of weight $1+\lceil s/r\rceil=3$.
In phase 2 the split itself suffices. In phase 3 each neighborhood
has size at most $d$ by the preceding stopping rule and contains
every small deficient set still in $W$ meeting $X$. The final
remainder has size at most $d$ or the required gap $(2t,4t]$.

\paragraph*{Weighted degree.}
Fix $v$. For each earlier $Y$ containing $v$ choose $d$ nodes
of $N_t(X)$, including exactly $a$ designated nodes of $X$.
Do the same for the $D$ in which $v$ is deleted, if any.
These groups are disjoint, since each lies in its own deleted $D$.
For $v\in N_j(X)$ the designated nodes are within $j+81a/80$ of $v$
and the others within $j+81a/80+t$. Their contribution
to~\eqref{eq:common} is at least
\[
          d(d-j-t-81a/80)+at=8t(7t-j)-7.1at .
\]
Using~\eqref{eq:pair} gives the following lower bounds in units of
$t^2$. In each line the bound for $D$ exceeds that for $Y$ by eight.
\begin{center}
\begin{tabular}{lccc}
\hline
& Earlier $Y$ & Current $D$ & Excluded by~\eqref{eq:common}\\ \hline
Phase 1 & $18.7$ & $26.7$ & $2\cdot18.7+26.7=64.1>64$\\
Phase 2 & $11.6$ & $19.6$ & $4\cdot11.6+19.6=66>64$\\ \hline
\end{tabular}
\end{center}
Indeed, in phase 1 the two lines of~\eqref{eq:pair} give at least
$32-7.1\cdot1.5$ and $40-7.1\cdot3$ for $Y$, respectively.
In phase 2 we use $40-7.1\cdot4$. Hence a node deleted in phase 1
belongs to at most one earlier $Y$. Counting also its current $Y$,
the split and the pivot area, its weighted degree is at most
$1+1+2+3=7$. In phase 2 it is at most $3+1+2=6$.

In phase 3 each neighborhood containing $v$ supplies $a$ deleted
nodes contributing at least $a(7t-81a/80)>9.4t^2$ by concavity on
$[2t,4t]$. Earlier groups contribute even more. Since $7\cdot9.4>64$,
at most six areas contain $v$ before the last one.

\paragraph*{Separation at a cutoff.}
Whenever an integral area of size greater than $d$ is taken with
cutoff $s$, there was no candidate of index in $(s,2s]$ in that
area. For $s\ge2$ take the list of index $a=\lfloor s\rfloor+1$.
Every listed set meets the area in at most $s$ nodes, and every
required inner part lies in one such intersection by part 1.
Separate on each intersection as in Section~\ref{sec:impl}.
For $s<2$ there is nothing to cover. This completes the proof of
Lemma~\ref{lem:decomp} for $t=d/8$, subject to the candidate lemma.

\subsection*{A.3\quad Proof of Lemma~\ref{lem:lists}}

\paragraph*{Constructing the lists.}
Enumerate the unions $C$ of $i$ closed out-neighborhoods, $1\le i\le24$,
with $|C|\le k+a$. For each, put $\varepsilon=1/20$ and
\[
 c=|C|-k,\qquad b=\frac{a-(1-\varepsilon)c}{8},\qquad
 X_0=\{u\in V:|N[u]\setminus C|\le b\}.
\]
Each list has at most $\sum_{i=1}^{24}\binom ni=O(n^{24})$ entries. To prove part 1, let
$A$ be deficient with $|A|\le a$. Start with $C=N[u]$ for any $u\in A$.
While some $v\in A$ has $|N[v]\setminus C|>b$, add $N[v]$ to $C$
and recompute $b$. Throughout, $C\subseteq N[A]$, so $c<a$.
Each addition multiplies $a-(1-\varepsilon)c$ by less than
$(7+\varepsilon)/8=141/160$. This quantity starts at most $a$ and
stays above $\varepsilon a$. Since $(141/160)^{24}<\varepsilon$,
24 additions are impossible. There are at most 23 additions
after the initial neighborhood, hence at most 24 neighborhoods
in the union. The resulting $X_0$ contains $A$.

For part 2, two nodes $u,v$ of a candidate have
$|N[u]\cup N[v]|\le |C|+2b$. Hence
$\operatorname{diam}(X)\le c+2b\le81a/80$.

\paragraph*{Neighborhood sizes and minimality.}
Suppose $|N_r(X)|>d$ and $|N_j(X)|=d+e$ with $j\ge r$.
For $u\in N_i(X)$ choose a nearest $v\in X$. Then
$|N[u]\setminus C|\le\rho(u,v)+|N[v]\setminus C|\le i+b$.
Count pairs $(u,v)$ with $u\in N_j(X)$ and $v\notin C\cup N[u]$.
Using $a$ nodes of $X$, another $d-a$ nodes of $N_r(X)$ and the
remaining $e$ nodes, the indegree bound gives
\[
 a(d-c-b)+(d-a)(d-c-b-r)+e(d-c-b-j)\le(d-1)(d-c).
\]
Rearranging gives
\begin{equation}\label{eq:proxy}
               e(d-c-b-j)<(d-a)r+db .
\end{equation}
We have $c+2b\le81a/80$ and $1.5c+9.5b\le1.6a$ by substitution.
For part 3 take $r=t$. Subtracting $1.5t(d-c-b-j)$ from both sides gives
\[
 (e-1.5t)(d-c-b-j)<(0.6a+1.5j-4t)t .
\]
For $D$ the right side is negative in both cases
($j=2t$, $a\le1.5t$, or $j=t$, $a\le4t$), and $d-c-b-j>0$. For $Y$ in the first line take $j=3t$.
The coefficient of $e-1.5t$ exceeds $3t$ and the right side is at most
$1.4t^2$, giving $e<2t$. In the second line take $j=2t$.
If $e\ge a$, then $d-c-b-j>t$ gives $a-1.5t<0.6a-t$,
contrary to $a>1.5t$. Thus removing $N_t(X)$ in the first case
or $X$ in the second leaves $|Y|\le d$.

For part 4 suppose $a\le4r$, $r\le3t/4$ and $|N_r(X)|>d$.
If $|N_{2t}(X)|\ge d+2r$, then~\eqref{eq:proxy} gives
\[
             4t+a-2c-2b < 8tb/r \le 32tb/a .
\]
This is impossible. The difference between the leftmost and rightmost
expressions is affine in $c$. Its values at $0$ and $a$ are
$3a/4$ and $3.8t-81a/80$, both positive since $a\le3t$.\qed

\section{From 13 to 12 by improving the completion}\label{sec:save}

We improve the completion bound $\beta+1$ in Lemma~\ref{lem:local}
to $\beta$ when $\beta\ge4$. In particular, for $p=\max\{2,d/8\}$
the completion costs at most $4\tau(f)$, since $\beta+1\le4$ when
$\beta<4$. With Appendix~\ref{sec:seven} this gives
$7+4=11$ in Theorem~\ref{thm:generic} and $1+7+4=12$ for {\kcs}.

\paragraph*{One fewer credit.}
Keep the threshold $q=\beta-1$ of Section~\ref{sec:round}, but give
each edge only $q$ credits.
To keep a credit on every edge still in use we require $|S|\le qp$
in addition to $|S|<d/2$. When no such pivot exists, we round a
single edge. The following lemma ensures that we can afford it.

\begin{lemma}[Rounding an edge]\label{lem:round}
Let $f$ be integer-valued, zero on nonproper bisets, and satisfy
\eqref{eq:cross}. Let $\mathcal R$ be its positive family.
Suppose $|A|<d$ for every $\bs A\in\mathcal R$. Let $x$ be a nonzero
extreme point of $P(f)$ with $x_e<1$ for every edge. If $|A|>\ell\ge d/3$ for every $x$-tight $\bs A\in\mathcal R$,
some edge $e$ with $x_e\ge1/2$ covers two $x$-tight
members $\bs A\subsetneq\bs B$ such that
\[
                      |A|<d-\ell,\qquad |B|>2\ell .
\]
\end{lemma}

\paragraph*{Modified algorithm.}
At each iteration take a minimum-price extreme point $x$ as before.
Apply the first applicable rule.
\begin{enumerate}
\item If $x$ is integral, buy its support and end the loop.
\item If an $x$-tight $\bs S$ has $|S|\le qp$, buy its pivot cover,
charge credits and set aside every remaining biset $\bs A$ with
$h(v)=q$ for some $v\in A^*$, updating $h$ as in Section~\ref{sec:round}.
\item Otherwise buy an edge with $x_e=1$ if one exists. If none
exists, buy an edge with $x_e\ge1/2$ and at least two credits left.
\end{enumerate}
We have $qp<d/2$ and $(q+1)p\ge d/2$. The pivot inner parts
are disjoint and~\eqref{eq:visits} gives $|A|<d-qp\le d/2+p$
for every biset set aside. As in Section~\ref{sec:round}, restore all
still uncovered bisets of the original area and all unpurchased
edges at their original costs. Buy an optimal integral LP solution.

\paragraph*{Why one fewer credit suffices.}
Let $uv$ cover $\bs A\in\mathcal R$ at the start of an iteration.
By~\eqref{eq:credits} we need only show that an extra charge forces
$h(v)\le q-2$. At the pivot $\bs S$ responsible for such a charge,
$v\notin S^*$. Hence $uv$ covered some $\bs C\subseteq\bs S$ in
the family at that step.

Since $u\in A\cap C\subseteq A\cap S$, we obtain from~\eqref{eq:survive}
\begin{equation}\label{eq:extra}
 |A|>d-|S|,\qquad
 |A\cup C|\ge |A\cup S|-|S\setminus C|>d-|S|+p .
\end{equation}
Both $A^*$ and $C^*$ contain $v$. The $h(v)$ pivot inner parts counted
at $v$ avoid $A$ as above and $C$ by disjointness. Thus
\[
 d>|A\cup C|+h(v)p>d-|S|+(h(v)+1)p .
\]
Since $|S|\le qp$, we have $h(v)<q-1$. Even with the extra charge,
at most $q-1$ credits have been spent.

\paragraph*{Why rule 3 works.}
Suppose we reach rule 3 with all coordinates below one. Every
$x$-tight biset has inner size greater than $\ell=qp$, where
$\ell\ge\frac{q}{q+1}\frac d2\ge3d/8$. Take $uv$ and
$\bs A\subsetneq\bs B$ from Lemma~\ref{lem:round}. The smaller
biset excludes an extra charge by~\eqref{eq:extra}, since
$|A|<d-\ell$. The larger gives, by~\eqref{eq:visits},
\[
              h(v)p<d-|B|<d-2qp\le2p .
\]
At most one credit was spent. Since $q\ge3$, at least two
credits remain. Scanning the edges finds a suitable one. In either case of rule 3 the price
of the chosen edge times its $x$-value is at least its cost.
Thus~\eqref{eq:drop} pays for this purchase as well. The proof of Section~\ref{sec:round} now gives
$(q+1)\tau(U)=\beta\tau(U)$, as claimed.

\subsection*{Proof of Lemma~\ref{lem:round}}
Discard the zero coordinates and use the matrix of the tight bisets
$\mathcal T$ constructed in Section~\ref{sec:integrality}. We give each column
one token. Suppose the conclusion fails. We will give every row at least one
token and have tokens left over, contradicting squareness.

\paragraph*{Each biset of $\mathcal T$ contains at most two minimal members.}
Incomparable members below a common member have disjoint inner parts,
since they share a co-set node. Each member therefore contains at
most two minimal members of $\mathcal T$, as three would have total
inner size greater than $3\ell\ge d$. Partition $\mathcal T$ into
$\mathcal T_1,\mathcal T_2$ according to whether they contain one or
two minimal members, counting themselves if minimal. Within each class the members below a fixed $\bs Y$ of that class
form a chain. They contain exactly the minimal members contained
in $\bs Y$, so no two have disjoint inner parts.

\paragraph*{What an edge covering bisets of both classes tells us.}
Call a minimal member $\bs B$ of $\mathcal T_2$ a \textbf{branching
member}. Its two maximal proper submembers in $\mathcal T$ are its
\textbf{children}. Indeed, the proper submembers containing either
fixed minimal member form a chain, and none contains both.
A column meeting both classes covers a branching member and one of
its children. If it covers $\bs X\in\mathcal T_1$ below
$\bs Y\in\mathcal T_2$, let $\bs B$ be the least member of $\mathcal T_2$ contained
in $\bs Y$. It contains both minimal members of $\bs Y$. It is therefore
comparable to $\bs X$ and lies between $\bs X$ and $\bs Y$.
The column covers $\bs B$ and the child $\bs A$ containing
$\bs X$. Since the two children have disjoint inner parts of size
greater than $\ell$, we have $|B|>2\ell$ and $|A|<d-\ell$. It remains
to show that some column meeting both classes has $x_e\ge1/2$.

\paragraph*{Some column meeting both classes has $x_e\ge1/2$.}
Suppose otherwise. Take row differences separately in each class
as in Section~\ref{sec:integrality}, negating the resulting rows
of $\mathcal T_1$. Here a column can have more than two nonzero
entries. We use the differences only to distribute tokens.

At a $+1$ give the row $x_e$, and at a $-1$ give it $1-x_e$,
except for the payments to children described below. These payments
agree modulo one with the contributions to the transformed equations.
A column covering no branching member meets only one class and spends
at most one token.

Fix a branching member $\bs B$. Pool the tokens of the $N$ columns
covering $\bs B$. These pools are disjoint: branching members are incomparable,
whereas the members covered by any edge form a chain.
We may spend the $N$ tokens jointly; individual columns need not
fund their own payments. In $\mathcal T_2$ each such column has just a $+1$,
since $\bs B$ is minimal in that class. Their payments in
$\mathcal T_2$ total $x(\bs B)=f(\bs B)$.

Group the columns that also meet $\mathcal T_1$ by the child of
$\bs B$ they cover. In each group $G$ the $-1$ entries in
$\mathcal T_1$ are all at that child. Pair the columns arbitrarily.
A pair $e,e'$ pays the child $1-x_e-x_{e'}>0$, and a singleton pays
$1-x_e>0$. The child receives
$\lceil |G|/2\rceil-x(G)$ from the group, still congruent to
$-x(G)$ modulo one. All $+1$ entries keep their usual payments.
Every transformed row is nonzero, since the row operations
preserve nonsingularity. All payments are positive and agree modulo
one with the corresponding transformed equation. The total
received by each row is a positive integer, and hence at least one.
Individual payments need not be integers.

Let $m=\sum_G |G|$. Budget $x_e$ for a possible $+1$ in $\mathcal T_1$
for every grouped column, even if that entry is absent. The total
budget for the pool is the integer
\[
 \Pi(\bs B)=f(\bs B)+\sum_G\lceil |G|/2\rceil .
\]
The payments $x(G)$ budgeted for the $+1$ entries cancel
the terms $-x(G)$ in the payments to the children. There are at most
two groups. Since their columns have $x_e<1/2$ and all others have
$x_e<1$, we have
\[
 \Pi(\bs B)<(N-m)+m/2+m/2+1=N+1 .
\]
For $m=N$, the strict inequality follows from the grouped columns;
for $m<N$, it follows from the other columns. Thus $\Pi(\bs B)\le N$.
Whenever a budgeted $+1$ is absent, the actual payment is smaller
than this integer budget by $x_e$. This saving survives the passage
from $\Pi(\bs B)<N+1$ to $\Pi(\bs B)\le N$.

Finally choose a column covering a minimal member of $\mathcal T$.
Such a column exists since every basis row is nonzero. It has no
$+1$ in $\mathcal T_1$. In a pool it saves the budgeted $x_e$,
and outside a pool it spends at most $1-x_e$. Some tokens
remain, contradicting squareness.\qed

\section{Bounds as a function of $d$}\label{sec:degree}

After a degree cover every $\bs A\in\FF_J$ has $2\le |A|\le d-1$.
For $d\le2$ a minimum-cost degree cover is therefore optimal in both
models. In the undirected case the LP need not be integral (consider a
triangle with $k=1$), but Corollary~\ref{cor:undir} with $R=1$ already
gives the claimed LP bound since completion costs zero.

For $d\ge3$ let $R$ be the cost factor for completing any directed
degree cover relative to the residual LP. We prove the following ratios
by choosing the degree cover at modified costs.
\[
 \boxed{\text{directed}\quad 1+R-R/d}\qquad
 \boxed{\text{undirected}\quad 1+2R-(2R-2)/d}.
\]
\begin{center}
\begin{tabular}{lll}
\hline
$d$ & Completion factor $R$ & Reason\\ \hline
$1,2$ & $0$ & $\FF_J=\varnothing$\\
$3$--$6$ & $1$ & $d-1\le d/2+2$ (Lemma~\ref{cor:large})\\
$7$--$16$ & $\lceil d/4\rceil$ & Pivots with $|S|<d/2$\\
$\ge17$ & $\min\{11,\lceil(d-2)/4\rceil\}$ &
Pivots with $|S|\le d/2-2$ and rule 3, or Theorem~\ref{thm:generic}\\ \hline
\end{tabular}
\end{center}

\paragraph*{Completing any degree cover.}
For $d\ge7$ use Appendix~\ref{sec:save} with $p=2$ and retain
the integer slack in~\eqref{eq:one}. By~\eqref{eq:visits},
$|A|+2h(v)\le d-1$. On restoring all originally eligible bisets
still uncovered, the LP is integral if $d-1-2q\le d/2+2$.
For an extra charge, $|A\cup S|\ge d+1$ and $|S\setminus C|\le |S|-2$
in~\eqref{eq:extra}, so
\[
              d-1-2h(v)\ge |A\cup C|\ge d-|S|+3 .
\]
Thus $|S|\le2q+1$ implies $h(v)\le q-2$, as required.

For $7\le d\le16$ put $q=\lceil d/4\rceil-1$. Then $2q\ge d/2-2$
and every integer $|S|<d/2$ is at most $2q+1$. Pivots suffice.

For $d\ge17$ put $q=\lceil(d-2)/4\rceil-1\ge3$. Then
$2q\ge d/2-3$. Use pivots of size at most $\ell=d/2-2\le2q+1$.
If none exists at a nonintegral extreme point, use rule 3.
When all coordinates are below one, Lemma~\ref{lem:round} gives
$|A|<d/2+2$ and $|B|>d-4$. The first excludes an extra charge
and the second implies $h(v)\le1$. The cost in both ranges is at
most $(q+1)\tau(f_J)$. Theorem~\ref{thm:generic} gives the alternative
$11\tau(f_J)$.

\paragraph*{Directed degree cover.}
Let $x$ be optimal in $P(f)$. An edge bought now need
never be paid for again. Restricting $x$ to $E\setminus J$ shows that
the total cost is at most
\[
 c(J)+R\tau(f_J)\le R\tau+\sum_{e\in J}c_e(1-Rx_e).
\]
Buy a minimum-cost degree cover at costs
$\widehat c_e=c_e(1-Rx_e)$, including all edges of nonpositive
modified cost. Negative modified costs cause no difficulty:
include these edges first, then solve the remaining bipartite
degree-cover problem with nonnegative costs.
We claim that $\widehat c(J)\le(1-R/d)\tau$.

Put $h=1-R/d>0$ and $\psi(z)=(z-R/d^2)/h$. Truncate $\psi(x_e)$ to
$[0,1]$ to obtain $y_e$. For any indegree or outdegree constraint,
take all incident edges of the prescribed direction with $y_e=1$.
If $m>0$ units are still needed, at most $d-1+m\le dm$ other edges
of that direction carry a total $x$-value of at least $m$.
Their total $y$-value is therefore at least $(m-dmR/d^2)/h=m$.

For $0\le z\le1$,
\[
             hz-(1-Rz)\psi(z)=\frac R h(z-1/d)^2\ge0 .
\]
The inequality $(1-Rz)\psi(z)\le hz$ survives truncation. It is
automatic if the truncated value is zero or $1-Rz\le0$, and otherwise
truncation can only decrease the left side. Integrality of the degree
cover polytope now gives $\widehat c(J)\le\widehat c y\le h\tau$,
as claimed.

\paragraph*{Undirected degree cover.}
As in Corollary~\ref{cor:undir}, the cost is at most
$2R\tau+\widehat c(J)$, now with $\widehat c_e=c_e(1-2Rx_e)$.
Put $a=2R-2$ and $h=1-a/d>0$ by the table. Buy all edges
$H=\{e:2Rx_e\ge1\}$, then minimize $\widehat c$ for the remaining
degree requirements. To prove $\widehat c(J)\le h\tau$, set
\[
              z_e=\frac{h x_e}{1-a x_e}\qquad(e\notin H).
\]
Since $x_e<1/(2R)$, we have $z_e<h/(2R-a)=h/2\le1/2$.
At a node still needing $b>0$ edges, the remaining incident edges
have total $x$-value at least $b$ and number at most $d-1+b\le db$.
Their average $\bar x$ is at least $1/d$. By convexity of
$ht/(1-at)$ their average $z$-value is at least
$h\bar x/(1-a\bar x)\ge\bar x$. Hence $z$ meets the residual degrees.

Apply Lemma~\ref{lem:odd}. Since $(1-2Rx_e)z_e\le x_e$,
\[
 (1-2Rx_e)(z_e+2z_e^2)\le(1-2Rx_e+2x_e)z_e=(1-a x_e)z_e=h x_e .
\]
The remaining cover costs at most $h\tau$ at the modified prices,
and $\widehat c(H)\le0$. This proves the undirected bound.
Both ratios increase with $R$, so $R\le11$ gives $12-11/d$ and
$23-20/d$. For $3\le d\le6$ we obtain $2-1/d$ and $3$.\qed

\section{The full residual LP and unit-demand covering}\label{sec:lp-comparison}

Let $J$ be a degree cover and $x$ a feasible solution of the full
residual LP on $E\setminus J$. Recall that $\FF_J$ consists of the
proper bisets uncovered by $J$ with boundary size less than $k$.

\paragraph*{Matching interpretation.}
For $\bs A\in\FF_J$ of demand $g$, give its covering edges capacities
$x_e$ and their endpoints capacity one in a bipartite flow network.
Both shores have size at least $g+1$, since they sum to $d+g$ and
each has size at most $d-1$. A cut using $j<g$ endpoint capacities
has edge capacity at least $g-j$ by moving those endpoints to the
boundary and applying the resulting biset inequality
(cf.~\cite[Proposition~3.6]{EneVakilian2014}). Hence the network admits
a flow of value $g$. If $x(\bs A)=g$, all covering edges are saturated,
so their $x$-values form a fractional matching. For integral $x$ we
obtain a matching of size $g$.

\paragraph*{The unit-demand cover LP can be much weaker.}
Replace the demand on every member of $\FF_J$ by one. This LP has
the same integral covers as the full residual LP, by the shrinking
argument in Section~\ref{sec:problem}, but their fractional values
can differ by an unbounded factor.

For an integer $m\ge2$, let $V=X\mathbin{\dot\cup}Y$ with
$|X|=|Y|=2m$, and let $k=m$, so $d=3m$.
Give every edge from $X$ to $Y$ cost one, and let $J$ contain all
other edges at cost zero. Then $J$ is a degree cover.
The members of $\FF_J$ have shores in $X,Y$ with sizes summing
to at least $3m+1$. The minimum product of their sizes is
$2m(m+1)$. The uniform vector on $X\times Y$ of value
$1/(2m(m+1))$ is feasible for the unit-demand LP.
It is optimal: averaging an optimum over permutations of $X$ and
$Y$ makes it uniform without changing its cost. The LP value is
therefore $2m/(m+1)$.

The full demand for shores $X,Y$ is $m$, giving an LP lower bound
of $m$. A matching of size $m$ from $X$ to $Y$ covers every member
of $\FF_J$: its two shores omit at most $m-1$ nodes of $X\cup Y$,
so some matching edge retains both endpoints. Hence both the full
LP and the integral optimum have value $m$.

Finally, add $9m^2-4m$ universally adjacent nodes, with zero-cost
edges in both directions, and increase $k$ by the same amount.
Every new node must lie in the boundary of any uncovered proper
biset. The demands and covering edges are unchanged, and now
$n=9m^2$ and $k=n-\sqrt n$.

\end{document}